\documentclass[twocolumn,noshowpacs,amsmath,amssymb]{revtex4-2}
\usepackage{graphicx}
\usepackage{amsfonts}% Include figure files
\usepackage{dcolumn}% Align table columns on decimal point
\usepackage{color}
\usepackage{CJK}
\usepackage{hyperref}
\usepackage{bm}

\begin{document}
\def\be{\begin{equation}}
\def\ee{\end{equation}}

\def\bc{\begin{center}}
\def\ec{\end{center}}
\def\bea{\begin{eqnarray}}
\def\eea{\end{eqnarray}}
\newcommand{\avg}[1]{\langle{#1}\rangle}
\newcommand{\Avg}[1]{\left\langle{#1}\right\rangle}

\def\ie{\textit{i.e.}}
\def\etal{\textit{et al.}}
\def\m{\vec{m}}
\def\G{\mathcal{G}}

\newcommand{\davide}[1]{{\bf\color{blue}#1}}
\newcommand{\gin}[1]{{\bf\color{green}#1}}

\title{Uncorrelated Yet Dependent: Higher-Order Correlations Between Global Times in a Brownian Bridge}
\author{Hanshuang Chen}\email{chenhshf@ahu.edu.cn}
\author{Yihao Wang}
\affiliation{School of Physics, Anhui University, Hefei 230601, China}
\begin{abstract}
Global temporal observables provide a useful characterization of the stochastic trajectories of fluctuating systems. Although different observables may exhibit identical marginal distributions and even vanish in their pairwise correlations, they can still retain nontrivial statistical dependence through higher-order correlations. Here, we investigate this phenomenon for two global times of a one-dimensional Brownian bridge: the time at which the trajectory reaches its maximum and the occupation time in the positive half-axis. Both observables are uniformly distributed over the duration of the bridge. By employing a Feynman--Kac formalism combined with a path-decomposition approach, we derive a perturbative expansion of their joint Laplace transform with respect to the variable conjugate to the occupation time and obtain analytical expressions for the associated mixed moments. We find that the covariance between the two observables vanishes exactly. Nevertheless, their higher-order correlations are nonzero, demonstrating that zero covariance does not imply statistical independence. In particular, we obtain explicit expressions for several mixed moments, which reveal a nontrivial dependence between the temporal location of the maximum and the occupation properties of the trajectory. Our results provide an analytical characterization of the subtle statistical dependence between two fundamental global observables of Brownian bridges.

%Global temporal observables characterize different aspects of stochastic trajectories, but their statistical dependence cannot always be captured by conventional correlation measures. Here, we investigate the joint statistics of two global times in a one-dimensional Brownian bridge: the time at which the trajectory attains its maximum and the occupation time in the positive half-axis. Although both observables are uniformly distributed over the duration of the bridge, their ordinary covariance vanishes exactly. By combining the Feynman–Kac formalism with a path-decomposition approach, we derive a perturbative expansion of their joint Laplace transform and obtain analytical expressions for several mixed moments. We find that the vanishing covariance does not imply statistical independence: nonzero higher-order mixed correlations persist. We further show that time-reversal symmetry accounts for the vanishing of a broader class of mixed correlations, while leaving correlations involving even powers of the centered maximum time unconstrained. Our results reveal how temporal symmetry shapes the statistical dependence between global observables and demonstrate the need for higher-order correlation measures to characterize constrained stochastic trajectories.

\end{abstract}
\maketitle

\section{Introduction}\label{sec1}

Global observables provide a useful way to characterize the
temporal structure of stochastic trajectories. Unlike
instantaneous observables, which describe the state of a system
at a given time, global observables depend on the entire
trajectory over a prescribed observation interval \cite{majumdar2005brownian}. Prominent
examples include the occupation time, the time at which a
trajectory attains its maximum, and the last-passage time
through a specified position. These quantities have attracted
considerable attention in the study of stochastic processes,
not only because their probability distributions often exhibit
nontrivial features, such as the celebrated arcsine law for
one-dimensional Brownian motion \cite{Levy1940ArcsineLaw,feller1971introduction,majumdar2005brownian}, but also because of their
clear physical interpretations and relevance to a variety of
applications.

The occupation time measures the cumulative
duration for which a stochastic trajectory remains in a given
region. It has been extensively studied in diverse systems, including Brownian motion with drift \cite{nyawo2017minimal,nyawo2018dynamical}, Gaussian stationary process \cite{majumdar2002large,ehrhardt2004persistence}, fractional Brownian motion \cite{sadhu2018generalized,sadhu2021functionals}, run-and-tumble particle \cite{SinghArcsinelaws_RTP,bressloff2020occupation,mukherjee2024large}, random acceleration process \cite{boutcheng2016occupation}, renewal processes \cite{godreche2001statistics,PhysRevLett.107.170601}, trap model \cite{burov2007occupation}, continuous-time random walk \cite{bel2005weak,barkai2006residence,del2025generalized}, heterogeneous diffusion \cite{singh2022extreme}, diffusion in a disordered potential \cite{PhysRevLett.89.060601,PhysRevE.73.051102} or under confinement \cite{grebenkov2007residence,kaldasch2022stiffness,kay2023extreme,huang2024extremal}, diffusion with stochastic resetting \cite{den2019properties,smith2023striking,yan2023breakdown,tazbierski2025arcsine}, noninteracting Brownian gas \cite{burenev2024occupation}, and noncrossing Brownian particles \cite{mukherjee2023dynamical}. It is also closely related to persistence properties in nonequilibrium systems, including colloidal
quantum dots \cite{brokmann2003statistical,stefani2009beyond},
thermodynamic currents \cite{barato2018arcsine,dey2022experimental}, and coherently driven optical
resonators \cite{ramesh2024arcsine}.

The time at which the global maximum is attained,
on the other hand, characterizes the temporal occurrence of an
extreme event and is relevant to problems involving extreme-value
statistics \cite{schehr2010extreme,majumdar2020extreme,majumdar2024statistics} and first-passage properties of stochastic processes \cite{redner2001guide,bray2013persistence}. For instance, in financial time series, it can be associated with the time at which an asset reaches its highest value over a given observation period. This topic has been studied in a broad range of stochastic systems, including constrained Brownian motions \cite{majumdar2008time}, random acceleration processes \cite{majumdar2010time}, run-and-tumble dynamics \cite{SinghArcsinelaws_RTP}, and diffusion with stochastic resetting \cite{singh2021extremal,mori2021distribution,mori2022time,huang2024extreme,guo2023extremal,guo2024extremal}, among others \cite{randon2007distribution,majumdar2010hitting,sadhu2021functionals,singh2022extreme,del2025generalized,huang2024extremal}. Beyond their intrinsic interest, the statistics of the extremal time are also relevant to convex hull problems \cite{PhysRevLett.103.140602,dumonteil2013spatial,chupeau2015convex,PhysRevE.103.022135,majumdar2021mean} and provide a means of identifying whether a stationary process is in equilibrium \cite{mori2021distribution,mori2022time}.

The last-passage time has been investigated in various stochastic systems, including diffusion in external potentials or bounded domains \cite{bao2006last,comtet2020last,kay2023extreme,huang2024extremal}, fractional Brownian motion \cite{sadhu2018generalized,sadhu2021functionals}, heterogeneous media \cite{singh2022extreme,del2025generalized}, run-and-tumble dynamics \cite{SinghArcsinelaws_RTP}, and stochastic resetting \cite{tazbierski2025arcsine}. Its applications range from electronic ring oscillators and fission studies to Monte Carlo capacitance calculations \cite{leung2004novel,robson2014truly,bao2004determination,hwang2006last,yu2021last}.

Despite extensive studies of the statistical properties of
individual global observables, much less is known about the
correlations between different global quantities. Understanding
these correlations is important not only from a fundamental
perspective, as they reveal statistical dependencies that
cannot be inferred from marginal distributions alone, but also
from a practical perspective. In particular, the joint
statistics of different global observables may allow one
quantity to provide information about another, potentially
reducing the need for costly or high-resolution measurements.
For example, in animal tracking, the occupation time in an
open habitat can be estimated using relatively inexpensive
sensors, while its correlation with the time of maximum
displacement may help identify the most informative times for
acquiring costly satellite images. Similarly, in financial time
series, the joint statistics of the times at which the global
maximum and minimum occur may provide useful information for
determining when to buy and sell an asset \cite{mori2019time,mori2020distribution}. Despite their
fundamental and practical significance, exact results for the
joint statistics of global observables remain scarce. Until recently, Hartmann and Majumdar investigated the pairwise
joint distributions of the occupation time, the time of the
maximum, and the last-passage time for one-dimensional
Brownian motion, revealing rich and nontrivial correlations
among these quantities \cite{hartmann2025exact}. We subsequently extended this line
of investigation to Brownian motion with stochastic resetting
and showed that the correlations exhibit a nontrivial
dependence on the resetting rate \cite{wang2026pairwise}. Related questions have also been considered for the temporal correlations of running maxima in Brownian motion \cite{PhysRevLett.117.080601} and the correlations between the maximum and the number of records in discrete-time random sequences \cite{Majumdar2026Records}. These findings highlight the rich and subtle correlations that can arise between global observables and motivate further investigations of their statistical dependence in other stochastic systems.

In this work, we investigate the statistical dependence between two global times in a one-dimensional Brownian bridge: the time at which the trajectory attains its maximum and the occupation time in the positive half-axis. A Brownian bridge describes a Brownian trajectory conditioned to return to its initial position after a prescribed time interval. For a bridge starting and ending at the origin, both observables are uniformly distributed over the interval of observation \cite{majumdar2008time}. This provides a particularly interesting setting in which to examine whether two global observables with identical marginal distributions are statistically independent.

To address this question, we combine the Feynman–Kac formalism with a path-decomposition approach. By introducing an absorbing boundary at a prescribed maximum level, we construct the joint Laplace transform of the maximum time and the occupation time. A perturbative expansion with respect to the Laplace variable conjugate to the occupation time then allows us to obtain several mixed moments analytically. We find that the ordinary covariance between the two observables vanishes exactly, in contrast to the nonzero covariance found for ordinary Brownian motion \cite{hartmann2025exact}. Nevertheless, their higher-order mixed correlations remain nonzero, demonstrating that the two observables are not statistically independent. We further identify the role of time-reversal symmetry in constraining the mixed correlations and explain why these symmetry-induced cancellations can coexist with nontrivial higher-order statistical dependence.

The remainder of this paper is organized as follows. Sec.~\ref{sec2} introduces the Brownian bridge and the global observables considered in this work. Sec.~\ref{sec3} formulates the Feynman–Kac equation for the occupation-time-dependent propagator. Sec.~\ref{sec4} develops the path-decomposition approach and derives the joint Laplace transform. Sec.~\ref{sec5} presents the mixed moments and correlation functions, together with their symmetry properties. Finally, Sec.~\ref{sec6} summarizes our results and discusses possible extensions.

\begin{figure}
	\centerline{\includegraphics*[width=1.0\columnwidth]{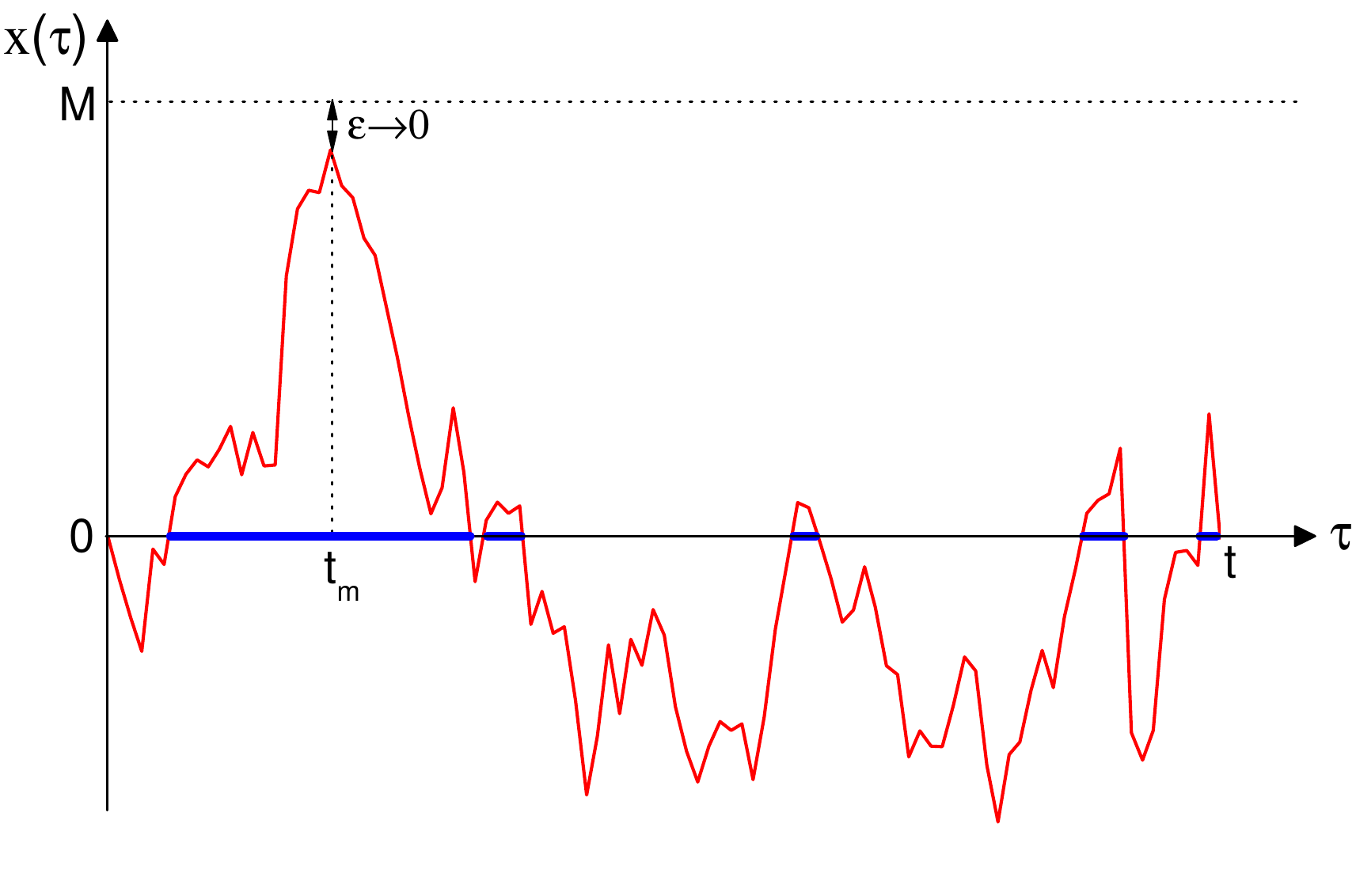}}
	\caption{Schematic illustration of a Brownian bridge $x(\tau)$ 
		starting and ending at the origin, $x(0)=x(t)=0$. The trajectory 
		reaches its maximum value $M$ at time $t_m$. The occupation time 
		$t_o$ in the positive half-axis is indicated by thick segments 
		along the time axis.}
	\label{fig1}
\end{figure}

\section{Brownian bridge}\label{sec2}

We consider a one-dimensional Brownian particle with diffusion
coefficient $D$. Its dynamics is described by the Langevin equation
\begin{equation}
\dot{x}(\tau)=\sqrt{2D}\,\xi(\tau),
\label{eq1.1}
\end{equation}
where $\xi(\tau)$ is Gaussian white noise with
\begin{equation}
\langle \xi(\tau)\rangle=0,\qquad
\langle \xi(\tau)\xi(\tau')\rangle=\delta(\tau-\tau').
\end{equation}
A Brownian bridge is a Brownian trajectory conditioned to start at
$x_0$ and end at $x_t$ over a time interval of duration $t$.
Equivalently, it can be generated by the time-dependent Langevin
equation \cite{majumdar2015effective}
\begin{equation}
\dot{x}(\tau)
=\frac{x_t-x(\tau)}{t-\tau}
+\sqrt{2D}\,\xi(\tau),
\label{eq1.2}
\end{equation}
with initial condition $x(0)=x_0$.  We note that Brownian bridges can also be constructed by conditioning an ordinary Brownian motion on its final position, through an equivalent Gaussian-process construction. 

In this work, we focus on a Brownian bridge that starts and ends
at the origin, i.e., $x(0)=x(t)=0$. For a given trajectory, let
$M$ denote its maximum displacement, which is attained at time
$t_m$. We also consider the occupation time $t_o$ in the positive
half-axis (see Fig.~\ref{fig1} for an illustration). Specifically, the definitions of these two times are as follows.
\begin{equation}
t_m=\mathop{\mathrm{arg\,max}}_{0\leq \tau\leq t}x(\tau),
\qquad
t_o=\int_0^t\theta[x(\tau)]\,d\tau,
\label{eq:intro_observables}
\end{equation}
where $\theta(x)$ is the Heaviside step function:
$\theta(x)=1$ for $x>0$ and $\theta(x)=0$ otherwise.

For a Brownian bridge from the origin to the origin, both $t_m$
and $t_o$ are uniformly distributed over the interval $[0,t]$:
\begin{equation}
P(t_m|t)=\frac{1}{t},\qquad
P(t_o|t)=\frac{1}{t},
\qquad 0<t_m,t_o<t.
\label{eq1.4}
\end{equation}
Our aim is to determine the joint statistics of these two
quantities, with particular emphasis on their correlations.

\section{Feynman--Kac equation}\label{sec3}

We first introduce
$G_0(x,t,t_o|x_0)$, the joint probability density for a Brownian
particle to be at position $x$ at time $t$, with accumulated
occupation time $t_o$, given that it started at $x_0$ at time
zero. We impose an absorbing boundary at $x=M$, where $M>x_0$.
The Laplace transform with respect to the occupation time is
defined as
\begin{equation}
\widetilde g_0(x,t,p|x_0)
=\int_0^t e^{-p t_o}
G_0(x,t,t_o|x_0)\,dt_o.
\label{eq2.1}
\end{equation}
According to the Feynman--Kac formula,
$\widetilde g_0$ satisfies
\begin{equation}
\frac{\partial \widetilde g_0}{\partial t}
=
D\frac{\partial^2\widetilde g_0}{\partial x^2}
-p\theta(x)\widetilde g_0,
\label{eq2.2}
\end{equation}
subject to the absorbing boundary condition
\begin{equation}
\widetilde g_0(M,t,p|x_0)=0
\end{equation}
and the initial condition
\begin{equation}
\widetilde g_0(x,0,p|x_0)=\delta(x-x_0).
\end{equation}

We further take the Laplace transform with respect to the
elapsed time:
\begin{equation}
\widetilde G_0(x,s,p|x_0)
=\int_0^\infty e^{-st}
\widetilde g_0(x,t,p|x_0)\,dt.
\label{eq2.3}
\end{equation}
The transformed Feynman--Kac equation becomes
\begin{equation}
D\frac{d^2\widetilde G_0}{dx^2}
-[s+p\theta(x)]\widetilde G_0
=-\delta(x-x_0).
\label{eq2.4}
\end{equation}

For simplicity, we consider $x_0\geq 0$. To solve
Eq.~(\ref{eq2.4}), we introduce
\begin{equation}
k_-=\sqrt{\frac{s}{D}},
\qquad
k_+=\sqrt{\frac{s+p}{D}},
\end{equation}
and define
\begin{equation}
U(x)=\cosh(k_+x)
+\frac{k_-}{k_+}\sinh(k_+x),
\qquad x\geq 0,
\end{equation}
together with
\begin{equation}
V(x)=\sinh[k_+(M-x)],
\qquad 0\leq x\leq M.
\end{equation}
The resulting Green function can be written in the compact
piecewise form
\begin{equation}
\widetilde G_0(x,s,p|x_0)=
\begin{cases}
\displaystyle
\frac{e^{k_-x}V(x_0)}{\Delta},
& x<0,\\[2ex]
\displaystyle
\frac{U(x)V(x_0)}{\Delta},
& 0\leq x\leq x_0,\\[2ex]
\displaystyle
\frac{U(x_0)V(x)}{\Delta},
& x_0\leq x<M,
\end{cases}
\label{eq2.5}
\end{equation}
where
\begin{equation}
\Delta
=D\left[
k_-\sinh(k_+M)+k_+\cosh(k_+M)
\right].
\end{equation}
This expression satisfies the absorbing boundary condition
at $x=M$, the continuity of the Green function and its first
derivative at $x=0$, and the derivative jump condition
\begin{equation}
D\left[
\frac{\partial \widetilde G_0}{\partial x}\bigg|_{x=x_0^+}
-
\frac{\partial \widetilde G_0}{\partial x}\bigg|_{x=x_0^-}
\right]=-1.
\end{equation}

\section{Path-decomposition method}\label{sec4}

We now calculate the joint distribution of the occupation time
$t_o$ and the time $t_m$ at which the maximum displacement is
attained. It is convenient to introduce the joint density
$P(t_o,t_m,M|t)$ of the three quantities $t_o$, $t_m$, and $M$.
The desired joint distribution is obtained by integrating over
the maximum displacement:
\begin{equation}
P(t_o,t_m|t)
=\int_0^\infty P(t_o,t_m,M|t)\,dM.
\label{eq3.1}
\end{equation}

To evaluate $P(t_o,t_m,M|t)$, we decompose a trajectory at the
time $t_m$ when its maximum is reached. The trajectory is thus
divided into two segments, as shown in Fig.~\ref{fig1}. The first segment starts at the
origin and approaches the maximum $M$ at time $t_m$, while
remaining below $M$. The second segment starts from the
maximum and returns to the origin at time $t$, without
exceeding $M$.

Since the absorbing propagator vanishes exactly at $x=M$, we
introduce a small positive parameter $\epsilon$ and consider
the intermediate position $M-\epsilon$. Let $t_o^L$ and
$t_o^R=t_o-t_o^L$ denote the occupation times in the positive
half-axis during the first and second segments, respectively.
The Markov property then gives
\begin{widetext}
\begin{align}
	P(t_o,t_m,M|t)
	={}&\lim_{\epsilon\to0^+}
	\mathcal N(t,\epsilon)
	\int_{\max(0,t_o-t+t_m)}^{\min(t_o,t_m)}
	dt_o^L
	\nonumber\\
	&\times
	G_0(M-\epsilon,t_m,t_o^L|0)
	G_0(0,t-t_m,t_o-t_o^L|M-\epsilon),
	\label{eq3.2}
\end{align}
\end{widetext}
where $\mathcal N(t,\epsilon)$ is a normalization factor to be
determined below. The integration limits ensure that the
occupation times of the two segments lie within their
respective time intervals.

We next take the Laplace transform with respect to $t_o$ and
$t_m$, and integrate over $M$. Defining
\begin{equation}
\widetilde P(p,s|t)
=\left\langle e^{-p t_o-s t_m}\right\rangle,
\end{equation}
we obtain
\begin{align}
	\widetilde P(p,s|t)
	={}&\lim_{\epsilon\to0^+}
	\mathcal N(t,\epsilon)
	\int_0^t e^{-s t_m}\,dt_m
	\int_0^\infty dM
	\nonumber\\
	&\times
	\widetilde g_0(M-\epsilon,t_m,p|0)
	\widetilde g_0(0,t-t_m,p|M-\epsilon).
	\label{eq3.3}
\end{align}
Here, we have used the convolution property of the Laplace
transform with respect to the occupation time.

The Green function in Eq.~(\ref{eq2.5}) is symmetric under
interchange of its initial and final positions. Consequently,
the two factors in the integrand of Eq.~(\ref{eq3.3}) have the
same functional form. In particular, expanding the
time-Laplace-transformed Green function near the absorbing
boundary gives
\begin{equation}
\begin{aligned}
\widetilde G_0(M-\epsilon,s,p|0)
&=\widetilde G_0(0,s,p|M-\epsilon)\\
&=\frac{\epsilon}{D U(M)}+O(\epsilon^2).
\end{aligned}
\label{eq3.4}
\end{equation}

An explicit inverse Laplace transform of
Eq.~(\ref{eq3.4}) with respect to $s$ is difficult to obtain.
We therefore expand the expression in powers of $p$:
\begin{equation}
\begin{aligned}
\widetilde g_0(M-\epsilon,t,p|0)
=&A_0(M,t)+A_1(M,t)p \nonumber \\&+A_2(M,t)p^2+O(p^3).
\end{aligned}
\label{eq3.5}
\end{equation}
Here, $A_n(M,t)$ denotes the coefficient of $p^n$ in the
Taylor expansion. In particular,
$A_1=\partial_p\widetilde g_0|_{p=0}$ and
$A_2=\frac{1}{2}\partial_p^2\widetilde g_0|_{p=0}$.
To leading order in $\epsilon$, the first three coefficients
are
\begin{widetext}
\begin{equation}
A_0(M,t)
=
\frac{M\epsilon}
{\sqrt{4\pi D^3t^3}}
\exp\left(-\frac{M^2}{4Dt}\right)
+O(\epsilon^2),
\label{eq3.5.1}
\end{equation}
\begin{align}
	A_1(M,t)
	=\frac{\epsilon}{4D}
	\bigg[
	\operatorname{erfc}\left(\frac{M}{2\sqrt{Dt}}\right)
	-\operatorname{erfc}\left(\frac{3M}{2\sqrt{Dt}}\right)
		-\frac{2M}{\sqrt{\pi Dt}}
	\exp\left(-\frac{M^2}{4Dt}\right)
	\bigg]+O(\epsilon^2),
	\label{eq3.5.2}
\end{align}
and
\begin{align}
	A_2(M,t)
	={}&\frac{\epsilon}{32D^2}
	\bigg[
	2M\sqrt{\frac{Dt}{\pi}}
	\exp\left(-\frac{25M^2}{4Dt}\right)
	\left(
	2\exp\left(\frac{6M^2}{Dt}\right)
	+9\exp\left(\frac{4M^2}{Dt}\right)-5
	\right)
	\nonumber\\
	&+2(M^2-2Dt)
	\operatorname{erfc}\left(\frac{M}{2\sqrt{Dt}}\right)
	+(2Dt-27M^2)
	\operatorname{erfc}\left(\frac{3M}{2\sqrt{Dt}}\right)
	\nonumber\\
	&+(25M^2+2Dt)
	\operatorname{erfc}\left(\frac{5M}{2\sqrt{Dt}}\right)
	\bigg]+O(\epsilon^2).
	\label{eq3.5.3}
\end{align}
where $\operatorname{erfc}(z)
=\frac{2}{\sqrt{\pi}}\int_z^\infty e^{-u^2}du$ is the complementary error function.
\end{widetext}

Substituting the expansion (\ref{eq3.5}) into
Eq.~(\ref{eq3.3}), we can determine the normalization factor
by setting $p=s=0$. Since
$\widetilde P(0,0|t)=1$, we have
\begin{align}
	1={}&\mathcal N(t,\epsilon)
	\int_0^t dt_m\int_0^\infty dM
	\nonumber\\
	&\times
	\frac{M^2\epsilon^2}
	{4\pi D^3[t_m(t-t_m)]^{3/2}}
	\exp\left[
	-\frac{M^2}{4Dt_m}
	-\frac{M^2}{4D(t-t_m)}
	\right].
	\label{eq3.6}
\end{align}
Carrying out the integrations yields
\begin{equation}
\mathcal N(t,\epsilon)
=\frac{2\sqrt{\pi D^3t}}{\epsilon^2}.
\label{eq3.7}
\end{equation}

Using this normalization factor and performing the integrations
over $M$ and $t_m$, we obtain the expansion
\begin{equation}
\widetilde P(p,s|t)
=P_0(s|t)+P_1(s|t)p+P_2(s|t)p^2+O(p^3),
\label{eq3.8}
\end{equation}
where
\begin{equation}
P_0(s|t)=\frac{1-e^{-st}}{st}.
\label{eq3.8.1}
\end{equation}
The coefficient of the linear term is
\begin{widetext}
\begin{align}
	P_1(s|t)
	={}&\frac{\sqrt{\pi t}}{8\sqrt{s}}
	\bigg\{
	\frac{16(e^{-st}-1)}{\sqrt{\pi st}}
	-3\sqrt{2}e^{st/8}
	\left[
	\operatorname{erf}\left(\frac{\sqrt{st}}{2\sqrt{2}}\right)
	-\operatorname{erf}\left(\frac{3\sqrt{st}}{2\sqrt{2}}\right)
	\right]
	\nonumber\\
	&+3\sqrt{2}e^{-9st/8}
	\left[
	\operatorname{erfi}\left(\frac{3\sqrt{st}}{2\sqrt{2}}\right)
	-\operatorname{erfi}\left(\frac{\sqrt{st}}{2\sqrt{2}}\right)
	\right]
	\bigg\},
	\label{eq3.8.2}
\end{align}
and the coefficient of the quadratic term is
\begin{align}
	P_2(s|t)
	={}&\frac{1}{24}\sqrt{\frac{t}{s^3}}e^{-9st/8}
	\bigg\{
	48\sqrt{st}
	\left(e^{9st/8}-e^{st/8}\right)
	\nonumber\\
	&+\sqrt{2\pi}e^{5st/4}(9st-56)
	\left[
	\operatorname{erf}\left(\frac{\sqrt{st}}{2\sqrt{2}}\right)
	-\operatorname{erf}\left(\frac{3\sqrt{st}}{2\sqrt{2}}\right)
	\right]
	\nonumber\\
	&+30\sqrt{6\pi}e^{7st/6}
	\left[
	\operatorname{erf}\left(\frac{\sqrt{st}}{2\sqrt{6}}\right)
	-\operatorname{erf}\left(\frac{5\sqrt{st}}{2\sqrt{6}}\right)
	\right]
	\nonumber\\
	&+\sqrt{2\pi}(56+9st)
	\left[
	\operatorname{erfi}\left(\frac{\sqrt{st}}{2\sqrt{2}}\right)
	-\operatorname{erfi}\left(\frac{3\sqrt{st}}{2\sqrt{2}}\right)
	\right]
	\nonumber\\
	&+30\sqrt{6\pi}e^{st/12}
	\left[
	\operatorname{erfi}\left(\frac{5\sqrt{st}}{2\sqrt{6}}\right)
	-\operatorname{erfi}\left(\frac{\sqrt{st}}{2\sqrt{6}}\right)
	\right]
	\bigg\}.
	\label{eq3.8.3}
\end{align}
\end{widetext}
Here, $\operatorname{erf}(z)$ and $\operatorname{erfi}(z)$
denote the error function and the imaginary error function,
respectively.

\section{Correlation functions}\label{sec5}

The joint moments of $t_m$ and $t_o$ can be obtained from
the double Laplace transform according to
\begin{equation}
\left\langle t_m^{k_1}t_o^{k_2}\right\rangle
=
(-1)^{k_1+k_2}
\left.
\frac{\partial^{k_1+k_2}\widetilde P(p,s|t)}
{\partial s^{k_1}\partial p^{k_2}}
\right|_{s=p=0}.
\label{eq3.9}
\end{equation}
Since Eq.~(\ref{eq3.8}) is known up to second order in $p$,
it allows us to calculate moments involving $t_o$ up to
second order. Higher-order moments can, in principle, be
obtained by extending the expansion to higher powers of $p$.

To eliminate the dependence on the total duration $t$,
we introduce the dimensionless variables
\begin{equation}
\tilde{t}_m=\frac{t_m}{t},
\qquad
\tilde{t}_o=\frac{t_o}{t}.
\label{eq4.1}
\end{equation}
Both variables are uniformly distributed over $[0,1]$.
Their first and second moments are therefore
\begin{equation}
\left\langle\tilde{t}_m\right\rangle
=
\left\langle\tilde{t}_o\right\rangle
=\frac{1}{2},
\qquad
\left\langle\tilde{t}_m^2\right\rangle
=
\left\langle\tilde{t}_o^2\right\rangle
=\frac{1}{3}.
\label{eq4.2}
\end{equation}

Using Eqs.~(\ref{eq3.8})--(\ref{eq3.9}), we obtain the
following mixed moments:
\begin{align}
	\left\langle\tilde{t}_m\tilde{t}_o\right\rangle
	&=\frac{1}{4},\nonumber\\
	\left\langle\tilde{t}_m^2\tilde{t}_o\right\rangle
	&=\frac{37}{240},\nonumber\\
	\left\langle\tilde{t}_m\tilde{t}_o^2\right\rangle
	&=\frac{1}{6},\nonumber\\
	\left\langle\tilde{t}_m^2\tilde{t}_o^2\right\rangle
	&=\frac{2263}{22680}.
	\label{eq4.3}
\end{align}

These mixed moments together with the marginal moments allow us to characterize the
statistical correlations between the two dimensionless global times. In particular, the covariance between two observables
$A$ and $B$ is defined as
\begin{equation}
\operatorname{Cov}(A,B)
=\langle AB\rangle-\langle A\rangle\langle B\rangle.
\end{equation}

We find that the covariance between $\widetilde t_m$ and $\widetilde t_o$ vanishes:
\begin{equation}
\operatorname{Cov}(\tilde{t}_m,\tilde{t}_o)=0.
\label{eq3.10}
\end{equation}
For comparison, the corresponding covariance for ordinary Brownian motion is nonzero and has the exact value $11/144$ \cite{hartmann2025exact}. However, the vanishing covariance in our case does not imply that the two random variables are statistically independent. Indeed, their higher-order correlations remain nonzero. For example,
\begin{equation}
\operatorname{Cov}(\tilde{t}_m^2,\tilde{t}_o)=-\frac{1}{80},
\label{eq3.11}
\end{equation}
whereas 
\begin{equation}
\operatorname{Cov}(\tilde{t}_m,\tilde{t}_o^2)=0.
\label{eq3.12}
\end{equation}
A further nonzero correlation is
\begin{equation}
\operatorname{Cov}(\tilde{t}_m^2,\tilde{t}_o^2)=-\frac{257}{22680}.
\label{eq3.13}
\end{equation}

These results show that, although the time of the maximum
and the occupation time are linearly uncorrelated, they are
not statistically independent. Their dependence is instead
reflected in higher-order correlation functions.

An additional insight can be obtained from the time-reversal symmetry of the Brownian bridge. Since the statistical properties of the bridge are invariant under the transformation $x(\tau)\to x(t-\tau)$, the time of the maximum transforms as $t_m\to t-t_m$, whereas the occupation time $t_o$ remains unchanged. Consequently, the joint distribution satisfies
\begin{equation}
	P(t_m,t_o|t)=P(t-t_m,t_o|t).
\end{equation}
This symmetry leads to the general relation
\begin{equation}
	\langle
	\left(t_m-{t}/{2}\right)f(t_o)
	\rangle=0,
\end{equation}
for any integrable function $f$. Thus, all mixed correlations involving an odd power of the centered maximum time $t_m-t/2$ vanish. In particular, the vanishing of
$\operatorname{Cov}(t_m,t_o)$ and
$\operatorname{Cov}(t_m,t_o^2)$ follows directly from time-reversal
symmetry, rather than from accidental cancellations in the analytical calculations. In contrast, this symmetry does not constrain mixed correlations involving even powers of the centered maximum time, which can remain nonzero, as demonstrated by our results. This observation provides a symmetry-based explanation for the coexistence of vanishing low-order correlations and nontrivial higher-order statistical dependence.

\begin{figure}
	\centerline{\includegraphics*[width=1.0\columnwidth]{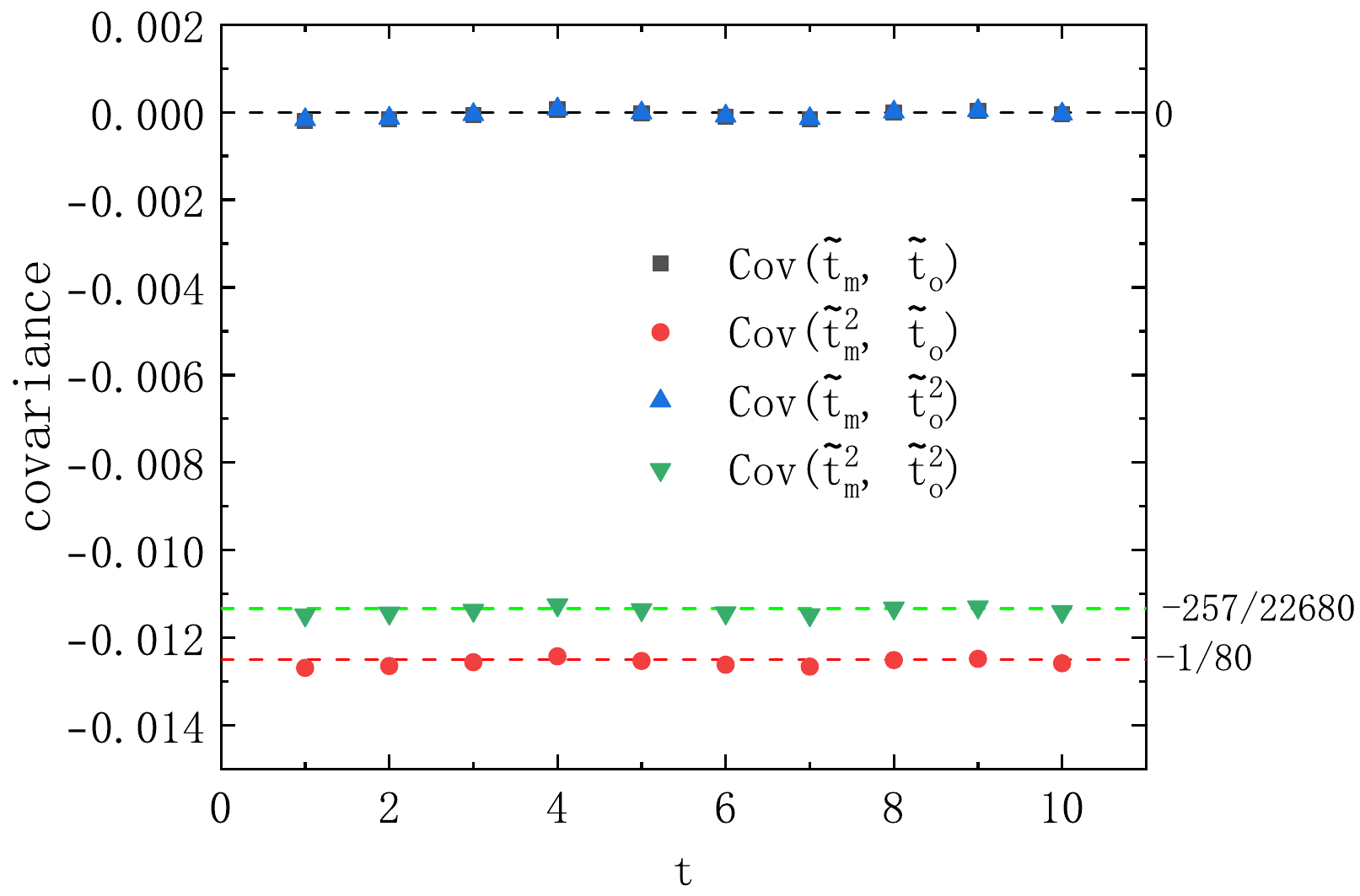}}
	\caption{Numerical results for the mixed covariances of the dimensionless time $\tilde{t}_m=t_m/t$ at which the maximum is reached and occupation time $\tilde{t}_o=t_o/t$. The gray squares, red circles, blue upward triangles, and green downward triangles represent, respectively, $\operatorname{Cov}(\tilde{t}_m,\tilde{t}_o)$, $\operatorname{Cov}(\tilde{t}_m^2,\tilde{t}_o)$, $\operatorname{Cov}(\tilde{t}_m,\tilde{t}_o^2)$, and $\operatorname{Cov}(\tilde{t}_m^2,\tilde{t}_o^2)$. The horizontal dashed lines indicate the corresponding theoretical predictions: $0$, $-1/80$, $0$, and $-257/22680$, respectively. The numerical results agree well with the analytical predictions.}
	\label{fig2}
\end{figure}

To verify our theoretical predictions, we perform numerical simulations of Brownian bridges and calculate the mixed covariances of the time at which the maximum is attained and the occupation time. The time step is set to $dt=10^{-4}$, and each data point is obtained by averaging over $10^6$ independent realizations. As shown in Fig.~\ref{fig2}, the numerical results agree very well with the theoretical predictions, confirming the validity of our analytical results.

\section{Conclusion}\label{sec6}
In this work, we have investigated the statistical
dependence between the time of the maximum and the
occupation time in a one-dimensional Brownian bridge.
Although both observables are uniformly distributed
over the duration of the bridge, their joint statistics
reveal a more subtle dependence structure.

By combining the Feynman--Kac formalism with a
path-decomposition approach, we have derived a
perturbative expansion of the joint Laplace transform
and obtained analytical expressions for several mixed
moments. Our results show that the two observables
are uncorrelated at the level of their ordinary
covariance, but are not statistically independent.
Their dependence is instead encoded in higher-order
mixed correlations.

The present study provides a starting point for investigating the statistical relationships between different global observables of constrained stochastic trajectories. Several extensions are worth pursuing. One direction is to investigate the joint statistics of the time of the maximum and the occupation time in fractional Brownian bridges \cite{Delorme2016}, where temporal correlations and non-Markovian effects may give rise to qualitatively different dependence structures. Another promising direction is to extend the present framework to Brownian bridges with stochastic resetting \cite{de2022optimal}. Preliminary numerical simulations suggest that the statistical correlations between global temporal observables exhibit a nontrivial dependence on the resetting rate, indicating that stochastic resetting may provide a means of tuning their statistical dependence. It would also be worthwhile to consider other pairs of global observables, such as the times at which the maximum and minimum are attained, and examine whether similar cancellations of low-order correlations can coexist with nonzero higher-order correlations. More broadly, our results highlight the importance of higher-order mixed moments in characterizing the statistical dependence between global temporal observables, particularly when conventional correlation measures fail to capture such dependence.

\begin{acknowledgments}
	This work is supported by the National Natural Science Foundation of China (Grant No. 11875069), the Key Scientific Research Fund of Anhui Provincial Education Department (Grant No. 2023AH050116), and Anhui Project (Grant No. 2022AH020009).
\end{acknowledgments}

%\bibliographystyle{apsrev}
%\bibliography{MV}

\end{document}